\pdfoutput=1
\documentclass[sigconf,screen,nonacm]{acmart}
\usepackage{algorithmic}
\usepackage{array}
\usepackage{textcomp}
\usepackage{pifont}
\usepackage{comment}
\setcopyright{none}
\hypersetup{hidelinks}

\makeatletter
\newcommand{\panelref}[2]{%
  \begingroup
  \edef\@currentlabel{\thefigure(#1)}%
  \label{#2}%
  \endgroup
}
\makeatother

\begin{document}
\title[RTA-SMA]{RTA-SMA: Harnessing Ray Tracing Accelerators
for Learned Speculative Memory Access in GPUs}
\author{Xinjin Gao}
\affiliation{%
  \institution{National University of Defense Technology}
  \city{Changsha}
  \country{China}}
\email{747282718@qq.com}

\author{Wei Chen}
\affiliation{%
  \institution{National University of Defense Technology}
  \city{Changsha}
  \country{China}}
\email{chenwei@nudt.edu.cn}

\author{Sen Yang}
\affiliation{%
  \institution{National University of Defense Technology}
  \city{Changsha}
  \country{China}}
\email{yangsen\_@nudt.edu.cn}

\author{Xia Zhao}
\email{zhaoxiahust@gmail.com}

\renewcommand{\shortauthors}{Gao et al.}

\begin{abstract}

GPU applications can be limited by memory accesses while leaving substantial bandwidth unused, because the requests that could use this bandwidth are exposed too late. Idle ray tracing accelerators (RTAs) offer the concurrency to issue such requests earlier. However, exploiting this capacity is challenging. Traversal-oriented RTA reuse relies on an explicitly supplied structure that determines what to access and how to proceed, whereas speculative application accesses have no such input. Our key insight is that the execution structure an RTA needs can be constructed online from demand accesses. Learned successor rules describe likely future accesses, while per-stream contexts track progress. Together, they provide executable memory work without an application-defined traversal structure. We present RTA-SMA, an architecture that learns these rules and combines them with progression contexts to drive concurrent speculative memory streams on idle RTAs. RTA-SMA reuses RTA state storage and asynchronous execution resources, with event-driven control advancing requests ahead of shader execution while keeping speculative work subordinate to demand traffic. Useful requests thus reach the memory system before demand execution exposes them, using otherwise idle bandwidth and reducing demand stalls. Across 20 workloads, RTA-SMA achieves a 1.46$\times$ geometric-mean speedup over the baseline GPU without RTA-SMA, with 0.8\% additional modeled RTA area.
\end{abstract}

\maketitle

\section{Introduction}
\label{sec:introduction}

A GPU application can be limited by memory accesses while leaving substantial bandwidth unused~\cite{lee2010many,mostofi2023snake}. While warps wait on outstanding loads, the requests in flight are often insufficient to use the available bandwidth. At such times, the streaming multiprocessors (SMs) may not yet have executed the instructions that expose future requests. By the time these requests arrive, the earlier bandwidth opportunity has passed. If some of their memory service can be performed earlier, the application can make better use of available bandwidth and reduce subsequent stalls without increasing peak bandwidth.

GPU data prefetching pursues this opportunity by issuing requests before the corresponding demand accesses. Prior work exploits recurring patterns across GPU threads and chains of load instructions to identify useful requests, while throttling limits speculative interference~\cite{lee2010many,mostofi2023snake}. Realizing this opportunity also requires execution resources where candidate requests must be generated, scheduled, tracked, and advanced independently of the SM instruction stream. Ray tracing accelerators (RTAs) already contain resources for much of this work. Their resident contexts, local scheduling, and asynchronous memory paths support concurrent traversals, yet can remain unused when applications do not invoke ray tracing. This creates an opportunity to use idle RTA capacity to serve future memory demand.

The missing ingredient is executable input. Traversal-oriented RTA reuse starts from tasks that already provide a compatible structure. TTA extends RTAs to traverse general trees, while Heliostat uses them to walk page tables~\cite{ha2024generalizing,feng2025heliostat}. These structures describe the objects to visit and the rules for moving between them. Heliostat+ also initiates predicted translations, but those requests still traverse existing page tables~\cite{feng2025heliostat}. 
Unfortunately, future application-data accesses provide no corresponding input. Their addresses emerge from control flow and data dependencies that the SMs have yet to execute~\cite{burtscher2012quantitative}. The challenge is therefore to supply an RTA with a description of useful future work, including both the accesses to issue and the state needed to continue across multiple streams.

\emph{Our key insight is that the execution structure required by an RTA can be constructed online from program behavior.} For speculative memory access, learned successor rules can supply the relationships needed to generate work, while progression contexts supply the state needed to execute it. A rule identifies a likely successor access from a current access or returned value and a context records where a stream is in applying these rules. Together, they provide an executable representation of future memory work even when the application supplies no traversal structure. The representation captures recurring access relationships, while the original program remains responsible for its architectural execution.

This representation is practical because demand execution exposes the information needed to build it. Load instruction addresses, effective addresses, and warp identities reveal repeated transitions and strides. Returned values and lightweight dependency tracking expose supported indirect-address relationships. For example, suppose several warps repeatedly execute a load at $Q$ at address $a+\delta$ after a load at $P$ at address $a$. A learned $P\!\rightarrow\!Q$ rule and the current $P$ access are sufficient to generate a candidate $Q$ request. If a subsequent relation is also known, a continuation carrying the predicted instruction address, data address, and depth can extend the chain. A relation can serve multiple execution contexts, keeping shared knowledge separate from each stream's progress. Learning these relations requires compact records, arithmetic updates, and consistency checks.

We present \textbf{RTA-SMA}, an architecture that turns these learned relationships into work for idle RTAs. RTA-SMA reuses ray-state storage for successor rules and progression contexts, and introduces a nonblocking interface that supplies demand-load events. Its modified pipeline interprets rule entries to generate candidate addresses and directs them to the existing asynchronous request path. This organization connects the information exposed by ordinary program execution to the resources already present in an RTA. In particular, state storage holds learned relations, scheduling selects ready work, and request tracking and response handling support concurrent memory operations. The additions provide the learning, address generation, and control needed to make that reuse possible.

Making the representation executable requires organizing the pipeline around when successor information becomes available. A successor derived from an on-chip address relation can be generated before the current request returns, whereas a value-dependent successor must wait for its input. RTA-SMA supports both through event-driven execution. A new path connects candidate generation to request issue, and bounded continuation events carry learned load chains back into the pipeline without waiting for data they do not consume. Returned values activate indirect successors through the response path. These mechanisms allow different access relationships to share the RTA's execution resources while making progress according to their actual dependencies.

Speculative advancement also requires different rules for learning and resource use. RTA-SMA trains relations from demand observations and prevents internally generated continuation events from reinforcing their own predictions. Its load-event interface allows demand execution to proceed even when speculative work cannot be admitted. Bounded lookahead and duplicate filtering constrain request generation, while demand-priority cache access, pressure-based admission, and cache-occupancy limits restrict interference. Together, these controls allow the RTA to advance useful memory work when resources permit and curb speculation as contention grows. Successful early requests use otherwise idle bandwidth and reduce the work remaining when the corresponding demands arrive.

This paper makes three contributions:
\begin{itemize}
  \item We identify learned successor rules and progression contexts as an executable representation of speculative memory work for RTAs, removing the need for an application-supplied traversal structure for this task.
  \item We design RTA-SMA to construct and execute this representation using RTA state storage, pipeline re-entry, and asynchronous memory resources, with demand-based learning and bounded speculative advancement.
  \item We evaluate RTA-SMA across 20 GPU workloads with diverse memory behaviors and on modern AI workloads, and quantify how access coverage and concurrent request capacity contribute to performance. RTA-SMA achieves a 1.465$\times$ geometric-mean speedup (up to 2.576$\times$) over the baseline GPU without data prefetching, with 0.8\% additional RTA area.
\end{itemize}

\section{Background and Motivation}
\label{sec:background}

\subsection{Bandwidth Headroom under Memory Stalls}
\label{sec:bandwidth-headroom}

\begin{figure}[ht]
  \centering
  \includegraphics[width=\linewidth]{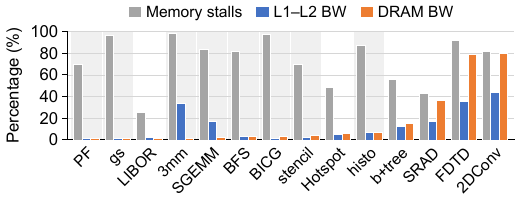}
  \caption{Memory stalls (fraction of recorded warp-stall reasons) and L1--L2/DRAM bandwidth utilization on an RTX 5090. Programs are sorted by DRAM utilization; shading marks $>60\%$ memory stalls and $<20\%$ DRAM utilization.}
  \label{fig:bandwidth-opportunity}
\end{figure}

GPU memory performance depends on when requests become available to the memory system. Warp scheduling overlaps computation with outstanding memory accesses~\cite{hong2009analytical,narasiman2011large,sethia2015mascar}, but the request stream remains constrained by instruction execution, synchronization, and data dependencies. Consequently, warps can wait on memory while too few requests are in flight to use the available bandwidth. Bandwidth left unused at that moment cannot serve requests exposed later unless those requests are identified and issued early.

Figure~\ref{fig:bandwidth-opportunity} shows this opportunity on a real GPU. We measured DRAM throughput and warp stall reasons for 14 programs on an NVIDIA RTX 5090. Eight of them spend more than 60\% of their warp stalls on memory while using less than 20\% of peak DRAM throughput; only FDTD and 2DConv approach the bandwidth limit. For the former programs, the bottleneck is not peak bandwidth but how late demand requests are exposed. If some of their future accesses are issued earlier and the fetched data remains available until consumption, the corresponding demands require less work from the lower memory hierarchy. The benefit depends on useful work moved earlier and the resulting reduction in demand stalls. Raising bandwidth utilization through redundant or inaccurate requests does not provide the same benefit.

GPU prefetching already exploits recurring access patterns to issue future requests, with admission and throttling mechanisms controlling interference~\cite{lee2010many,mostofi2023snake}. Our focus is the execution capacity available to support this work. An engine must maintain state for active streams, generate candidates, and sustain outstanding requests while the SMs continue executing. Idle bandwidth alone is insufficient. Useful successors must also be identifiable early enough, and their requests must be admitted without consuming the resources needed by demand execution. These conditions define the opportunity for using otherwise idle RTAs.

\begin{figure}[t]
  \centering
  \includegraphics[width=\columnwidth]{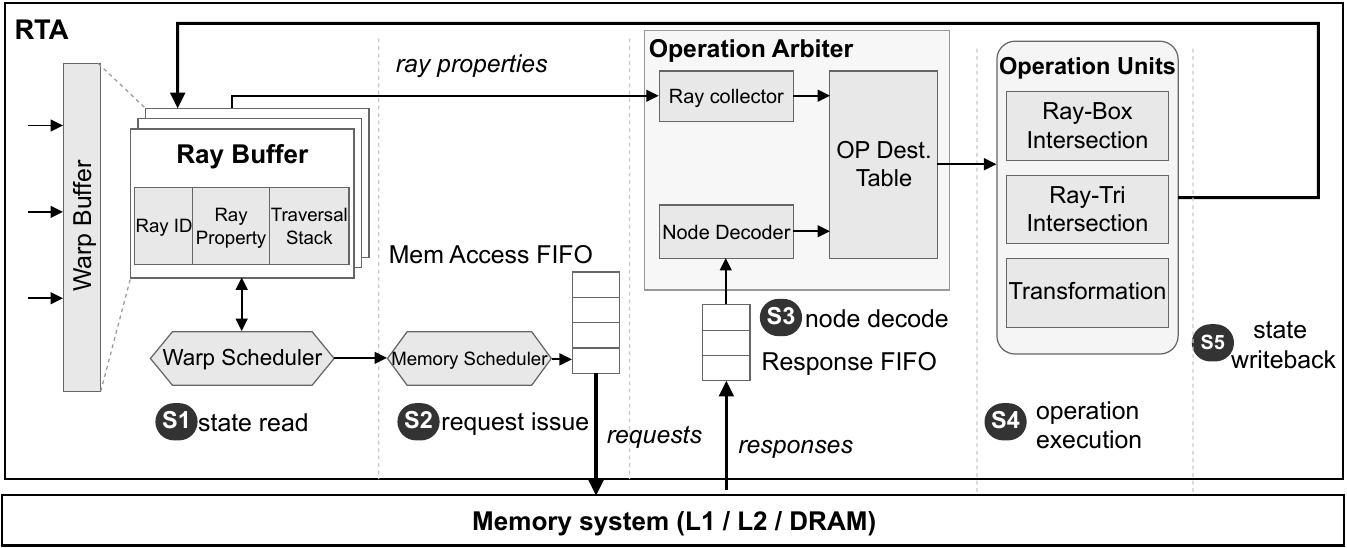}
  \caption{Representative RTA organization and functional positions S1--S5.}
  \label{fig:rta}
\end{figure}

\begin{table*}[t]
\centering
\caption{Information needed to construct and advance speculative RTA work.}
\vspace{-1em}
\label{tab:prefetch-mechanisms}
\footnotesize
\setlength{\tabcolsep}{4pt}
\renewcommand{\arraystretch}{1.18}
\begin{tabular}{@{}p{0.17\textwidth}p{0.28\textwidth}p{0.24\textwidth}p{0.25\textwidth}@{}}
\toprule
\textbf{Learned relation} &
\textbf{Demand-derived evidence} &
\textbf{Successor computation} &
\textbf{Advancement event and inputs} \\
\midrule
Load-PC transition (IT) &
Consecutive load PCs and addresses within a warp, corroborated across warps &
$(p,a)\mapsto(q,a+\delta)$ &
Demand or continuation event with the current PC and address. Continuations carry bounded chain depth. \\

Same-PC stride (IA) &
Successive addresses of the same load PC within a warp &
$a' = a+s_{\mathrm{intra}}$ &
Demand event with the current PC and address, matched to a trained stride. \\

Cross-warp stride (IW) &
Addresses of the same load PC across warps within a cooperative thread array (CTA) &
$a' = a+s_{\mathrm{inter}}\Delta w$ &
Demand event with the current PC, address, and warp identity, plus a permitted target context. \\

Value-address relation (ID) &
A head-to-tail dependency in which the tail address is formed from the tagged head value through supported operations &
$a_{\mathrm{tail}}=s\,v_{\mathrm{head}}+o$ &
Head-load response with the returned value and matching dependency metadata. \\
\bottomrule
\end{tabular}

\smallskip
\begin{minipage}{\textwidth}
\footnotesize
$a$ denotes the triggering address, $p$ and $q$ the predecessor and successor load PCs, $\delta$ the link offset, $s_{\mathrm{intra}}$ and $s_{\mathrm{inter}}$ the intra- and inter-warp strides, $\Delta w$ the warp-identity difference, $v_{\mathrm{head}}$ the returned head-load value, and $s$ and $o$ the scale and offset.
\end{minipage}
\end{table*}

\begin{figure}[t]
  \centering
  \includegraphics[width=\columnwidth]{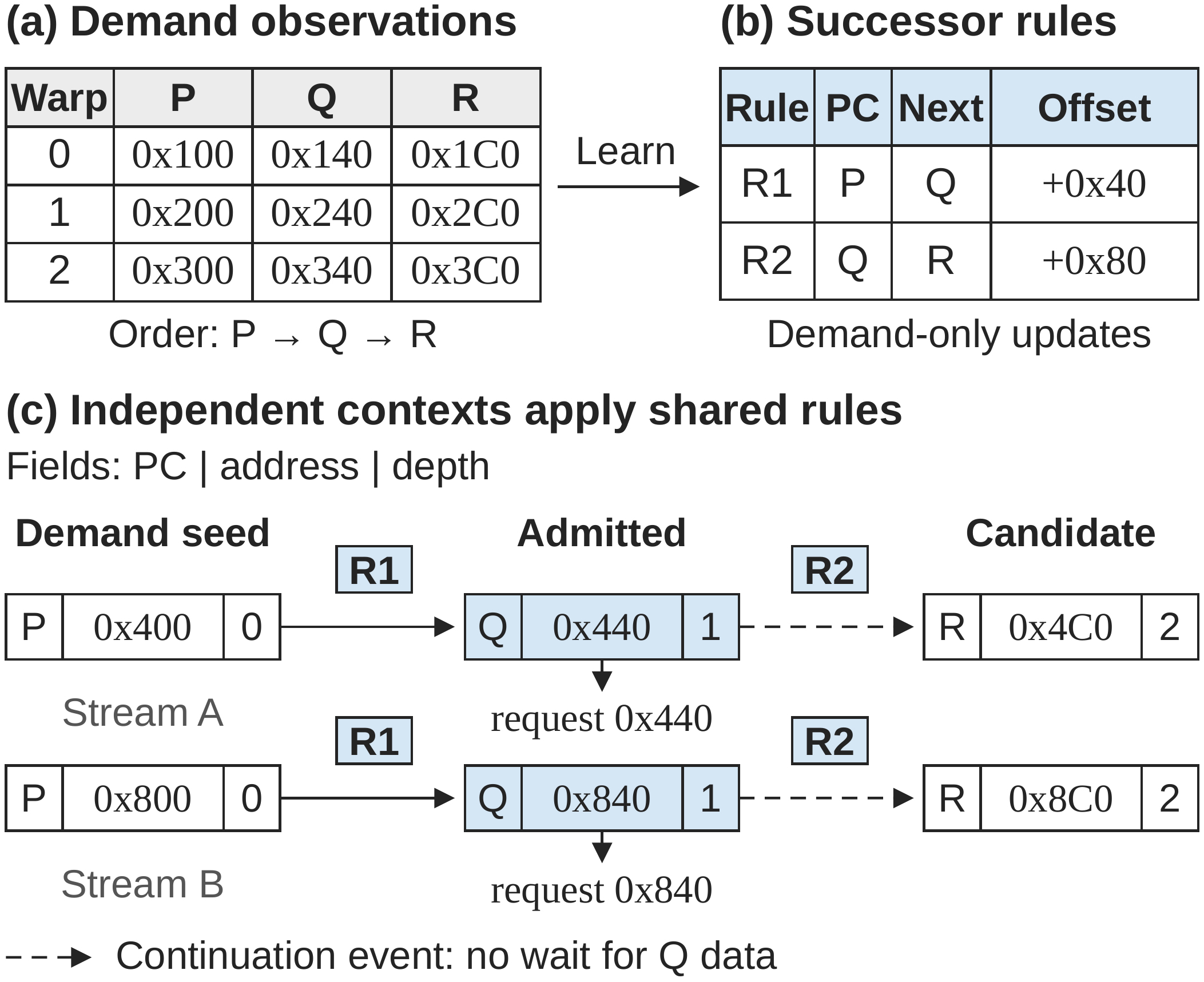}
  \vspace{-2em}
  \caption{Constructing RTA work with IT chains: (a) demand observations, (b) shared successor rules, and (c) independent contexts. Dashed arrows denote continuations that do not wait for data. Addresses are illustrative.}
  \label{fig:learned-work}
\end{figure}

\subsection{RTA Execution and Its Input Requirements}
\label{sec:rta-input}

Ray traversal operates on a bounding volume hierarchy (BVH) whose internal nodes describe bounding volumes and child locations~\cite{aila2009understanding,ylitie2017efficient}. A traversal context identifies the current work and preserves the state needed to continue it~\cite{burgess2020turing,nah2014raycore}. Figure~\ref{fig:rta} shows the representative RTA organization used in this work~\cite{saed2022vulkansim}.
Resident ray/warp state feeds a scheduler and an asynchronous memory path. Returned nodes are decoded, operation units process the required tests, and state is written back for subsequent scheduling. The functional positions S1--S5 describe this organization rather than a universal physical pipeline shared by all commercial RTAs.

This organization contains resources that can support speculative memory execution, i.e., resident state storage, local scheduling, request buffering, in-flight tracking, and response handling. Its usefulness extends beyond geometric computation~\cite{nagarajan2023rtknns,liu2024juno,henneberg2023rtindex,mandarapu2024arkade}. TTA adapts RTAs to general tree traversal, HSU extends ray-tracing units for hierarchical search, and Heliostat uses RTAs for page-table walks~\cite{ha2024generalizing,barnes2024extending,feng2025heliostat}. In these tasks, the target structure supplies the records to access and the rules for locating subsequent work. Different designs adapt the computation and execution interface to that structure.

The relevant boundary is the availability of traversal input. Prior RTA-related work can already predict or request work ahead of demand. For example, Heliostat+ initiates predicted translations, which still walk an existing page table~\cite{feng2025heliostat}. Future application-data accesses have no corresponding structure supplied to the RTA. Their addresses may depend on instructions and values that the SM has not yet processed. An address predictor can identify candidates, but using the RTA to sustain multiple speculative streams additionally requires a representation of their state, successor rules, and advancement events. That representation is the missing connection between address prediction and RTA execution.

\subsection{Learning Executable Work}
\label{sec:learned-work}

\emph{The execution structure needed for speculative memory access can be constructed from demand behavior.} For the access relationships targeted by RTA-SMA, this structure requires three elements: a learned rule that computes a candidate successor, a context that records a stream's current position, and an event that supplies the inputs needed to advance it. Together, these elements describe executable work without requiring the application to provide a traversal structure. Shared rules capture recurring relationships, while separate contexts allow those relationships to drive multiple streams.

Table~\ref{tab:prefetch-mechanisms} identifies the information needed to construct this work. Demand load PCs, effective addresses, and warp identities expose recurring load transitions and strides~\cite{lee2010many,koo2018cta,mostofi2023snake}. Dependency metadata and returned values additionally support indirect relations~\cite{lakshminarayana2014spare,guo2018bfs}. Each row connects the evidence used to learn a relation to its successor computation and the event that supplies its inputs. Address-based rules can advance from current or predicted addresses and learned offsets. Value-dependent rules require a returned head-load value. The inputs required by a rule therefore determine which event can advance its execution.

Figure~\ref{fig:learned-work} illustrates this construction. In (a), three warps exhibit the same $P\rightarrow Q\rightarrow R$ load sequence, with address offsets of \texttt{0x40} and \texttt{0x80}. These observations establish the two shared rules in (b). In (c), demand accesses to $P$ at \texttt{0x400} and \texttt{0x800} seed independent contexts. Each context contains a load PC, an address, and a lookahead depth. Applying the first rule generates $Q$ candidates at \texttt{0x440} and \texttt{0x840}, showing how one learned relationship supplies work for distinct streams.

Admitting a $Q$ candidate produces both a memory request and a continuation event carrying its predicted PC, address, and depth. The dashed path applies the second rule to generate an $R$ candidate without waiting for $Q$'s data, because this rule computes the successor from $Q$'s predicted address. The RTA can thus advance address generation while earlier requests remain outstanding. Each stream retains its own progress even though the streams share successor rules. Only demand observations update those rules, preventing speculative continuations from reinforcing their own predictions.

Online construction requires recent demand observations, compact relation parameters, and bounded progress records. Address differences, consistency checks, and confidence state support address-based learning. Dependency metadata associates returned head-load values with the supported indirect relations. Recent demand contexts retain training evidence, while continuation events carry speculative progress. This separation provides the information needed to advance multiple streams without materializing a tree of future accesses. Section~\ref{sec:trail-hardware} presents how RTA-SMA maps this representation onto RTA storage and asynchronous memory resources, and how it regulates speculative work to limit interference with demand execution.

\section{Constructing Executable Memory Work}
\label{sec:work-construction}

\begin{figure}[t]
  \centering
  \includegraphics[width=0.7\columnwidth]{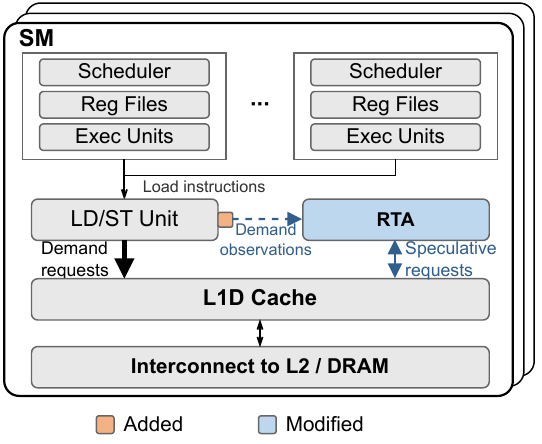}
  \caption{RTA-SMA system overview: demand-load observation and speculative RTA requests through the shared cache hierarchy.}
  \label{fig:trail-overview}
\end{figure}

RTA-SMA learns how one memory access leads to another and uses these relationships to construct work for the RTA. Its central design decision is to separate a reusable successor rule from the progress of each stream applying that rule. Demand observations, speculative continuations, and returned values supply the inputs needed to advance these streams. For the access relationships RTA-SMA supports, this organization provides executable memory work without an application-provided traversal structure. 
Figure~\ref{fig:trail-overview} places this organization within an SM where the load/store (LD/ST) unit supplies load events to the RTA, while demand requests follow their normal path to the L1 data cache (L1D).
This section describes how RTA-SMA learns and advances such work. Section~\ref{sec:trail-hardware} explains how the RTA executes it.

\subsection{Sharing Rules across Independent Streams}
\label{sec:work-state}

Different warps can follow the same address relationship while accessing different locations and advancing at different rates. A learned relationship can therefore be shared, while the current address and progress must remain specific to each stream. RTA-SMA indexes successor rules by the leading load of a stream and carries the inputs of each active stream in its events. This separation allows multiple streams to apply the same rule without introducing dependencies between their memory responses. 

A stream advances with the addresses the program computes. Loads that form their addresses from the same base register move together when that register is updated. RTA-SMA therefore tracks such loads as one stream. The first load leads the stream and keys its rules, and the others are recorded as offsets from it. A progression context records where a stream is, just as a ray context records where a ray is in its traversal, rather than each access the stream performs.

The rule table stores the learned rules. Each entry holds all rules keyed by one leading load: load-PC transitions (IT), intra-warp strides (IA), cross-warp strides within a CTA (IW), and value-dependent indirect relations (ID). These fields retain the successor parameters, training state, and context or boundary conditions that determine where a relation applies. The ID field identifies another stream whose addresses are formed from values loaded by this stream. An entry also carries a member descriptor that records the offsets of the other loads in the stream, and a compact footprint descriptor for the sectors associated with a predicted access. A rule generates candidates only when its training and applicability conditions permit prediction.

Each event supplies the inputs for one step of a stream. A demand-load event carries the load PC, base register and offset, effective address, warp slot, and access footprint. A chain continuation carries a predicted PC, address, and depth. A matching head-load response supplies the value needed by an indirect rule. The rules remain shared in the rule table, while these records preserve the progress of individual streams.

Learning requires a separate record of observed execution. The context table holds the progression contexts of each resident warp's demand streams. Each context records the leading load and current base address of a stream, and the table also retains the most recent leading load. A new leading load forms a relation sample with that record before replacing it. Speculative continuations do not modify these records. Consequently, advancing a predicted stream does not change the demand evidence used to learn its rules.

\subsection{Learning Rules from Demand Execution}
\label{sec:rule-learning}

RTA-SMA represents the access relationships introduced in the background as rules with parameters and confidence state. Learning determines the successor computation and the circumstances under which the rule can be used. The resulting fields supply the operands and control information needed for execution.

Consecutive leading loads within a warp expose load-PC transitions. A pair $(p,a)\rightarrow(q,b)$ identifies the predecessor and successor PCs, $p$ and $q$, and their effective addresses, $a$ and $b$. The IT field stores the successor PC $q$ and link offset $\delta=b-a$. Agreement across three warps enables the transition, which generates $(q,a+\delta)$ from a triggering access $(p,a)$. A relationship that remains stable across warps can be promoted for global use. Subsequent violations reduce confidence and can disable global prediction.

Observations of the same stream expose strides within and across warps. The IA learner compares the addresses of successive leading accesses of the stream within a warp and combines consistent observations across warps to learn a shared stride $s_{\mathrm{intra}}$. The IW learner uses access addresses and warp-identity differences among warps within the same CTA to learn the cross-warp stride $s_{\mathrm{inter}}$. The trained rules generate $a+s_{\mathrm{intra}}$ or $a+s_{\mathrm{inter}}\Delta w$ for an eligible target context, where $\Delta w$ is the warp-identity difference. The evaluated configuration adaptively adjusts the IA and IW degrees up to seven and four, respectively. Recursive continuation is used for IT chains.

Indirect accesses require a relation between a loaded value and a subsequent address. RTA-SMA supports the affine form
\begin{equation}
  a_{\mathrm{tail}}=s\,v_{\mathrm{head}}+o,
  \label{eq:trail-indirect}
\end{equation}
where $v_{\mathrm{head}}$ is the head-load value and $s$ and $o$ are the scale and offset. The SM associates a lightweight dependence tag with the head load's destination register. The tag propagates through supported additions, shifts, and immediate multiplications while accumulating the affine parameters, and is cleared by unsupported operations. When a demand tail load uses the tagged value to form its address, its demand event carries the observed tail PC and parameters to the RTA to train the ID field of the head's stream. The rule is enabled after the same association recurs. A matching head-load response subsequently provides the value needed to execute the rule.

All rule updates require demand-derived evidence. Confidence changes gradually, so a single inconsistent sample does not immediately replace a trained stride or erase accumulated support. Continuations cannot update the context table, relation parameters, or confidence. A speculative response may supply an input for address generation, but the prediction produced from that input does not constitute training evidence. Prediction confidence thus remains grounded in observed program execution.

\begin{table*}[t]
  \centering
  \caption{Events that construct and advance RTA-SMA work.}
    \vspace{-1em}
  \label{tab:trail-events}
  \normalsize
  \setlength{\tabcolsep}{3pt}
  \renewcommand{\arraystretch}{1.0}
  \begin{tabular}{@{}>{\raggedright\arraybackslash}p{0.18\textwidth}>{\raggedright\arraybackslash}p{0.29\textwidth}>{\raggedright\arraybackslash}p{0.5\textwidth}@{}}
    \toprule
    \textbf{Event} & \textbf{Information supplied} & \textbf{Permitted action} \\
    \midrule
    Demand-load observation & Warp slot, load PC, base register and offset, effective address, and footprint & Apply trained address rules and update progression contexts and relation evidence. \\
    Dependent-address observation & Observed head-to-tail association, tail PC, scale, and offset & Train the corresponding indirect relation from demand execution. \\
    Chain continuation & Predicted successor PC, address, and depth & Advance a trained IT chain within the lookahead bound. Do not update training state. \\
    Head-load response & Returned value and matching dependency metadata & Compute an indirect candidate and submit it to common admission. The response alone does not train a relation. \\
    \bottomrule
  \end{tabular}
\end{table*}

\subsection{Advancing When Inputs Become Available}
\label{sec:work-advancement}

The inputs of a rule determine when a stream can advance. Table~\ref{tab:trail-events} summarizes the events that supply these inputs and the state each event may modify. A demand-load event can both apply an already trained rule and provide a new learning sample. Candidate generation uses the existing rule state and need not wait for the update associated with that observation.

An admitted IT candidate can make the next transition executable before its memory request completes. For a context $(p,a,d)$ and a trained rule $(p\rightarrow q,\delta)$, RTA-SMA may create a continuation $(q,a+\delta,d+1)$. This event re-enters rule lookup using the predicted successor PC and address. If the next rule depends only on that address, the stream can advance while the request for $q$ remains outstanding.

For example, suppose $P\rightarrow Q$ and $Q\rightarrow R$ have offsets \texttt{0x40} and \texttt{0x80}. Streams seeded at \texttt{0x400} and \texttt{0x800} generate $Q$ requests at \texttt{0x440} and \texttt{0x840}. Their continuations can then generate $R$ candidates at \texttt{0x4C0} and \texttt{0x8C0} before either $Q$ response arrives. The streams share both rules, but each continuation advances from its own address.

An indirect rule has a different readiness condition because its inputs include returned data. A head-load response and the matching ID parameters enable Equation~\ref{eq:trail-indirect}, after which the tail candidate enters common admission. The returned tail value can in turn serve as the head value of the next indirect rule, so the RTA can advance multi-hop indirect accesses as data returns, without waiting for the SM to reach those loads. Address-based and value-dependent work therefore share the same organization but advance on different events. This distinction avoids imposing a memory-response dependency on rules whose inputs are already available.

RTA-SMA bounds IT advancement to a maximum chain depth of four in the evaluated configuration. Event-queue capacity and request budgets further limit admitted work. A continuation that cannot be admitted does not delay demand execution. The execution structure is thus constructed incrementally from stored rules and bounded progress records, without materializing a tree of future accesses.

\section{Executing Learned Work on the RTA}
\label{sec:trail-hardware}

The RTA provides storage, buffering, and tracking for concurrent memory operations. RTA-SMA uses these resources to execute learned work while adding the logic needed to learn rules, generate candidates, and control speculation. The implementation preserves independent stream progress and allows each rule to execute when its inputs are available. RTA-SMA operates when the RTA is available for speculative memory work, with native ray-intersection and traversal-stack operations inactive in this mode.

\begin{table*}[t]
  \centering
  \caption{RTA resources used to execute learned work. S1--S5 identify functional positions in the modeled baseline.}
    \vspace{-1em}
  \label{tab:trail-resource-mapping}
  \label{tab:rta-boundary}
  \normalsize
  \setlength{\tabcolsep}{3pt}
  \renewcommand{\arraystretch}{1.0}
  \begin{tabular}{@{}>{\raggedright\arraybackslash}p{0.18\textwidth}>{\raggedright\arraybackslash}p{0.07\textwidth}>{\raggedright\arraybackslash}p{0.11\textwidth}>{\raggedright\arraybackslash}p{0.43\textwidth}>{\raggedright\arraybackslash}p{0.16\textwidth}@{}}
    \toprule
    \textbf{Baseline resource} & \textbf{Position} & \textbf{Treatment} & \textbf{Role in RTA-SMA} & \textbf{Scale} \\
    \midrule
    Warp/Ray Buffer SRAM & -- & Retained & Holds the rule table, the context table, and auxiliary state. & 4 slots $\times$ 2.5\,KiB \\
    State read & S1 & Added (state matching) & Matches contexts and checks cached rule tags, with a set-associative lookup when the cached entry is stale. & 64 rule entries of 512\,b; one context row per resident warp \\
    Node decoder & S3 & Redefined & Applies trained address rules to generate candidates and expands them by member and footprint descriptors. & -- \\
    Memory scheduler & S2 & Redefined & Filters and admits candidates, prioritizes demand, and arbitrates speculative issue. & 2 per cycle \\
    Operation units & S4 & Added (Training ALU) & Trains and updates rules, adjusts prefetch degree, and computes indirect addresses. & -- \\
    Writeback & S5 & Retained & Writes back learning state. & -- \\
    Access FIFO, miss-status resources, response FIFO & -- & Retained & Buffer, track, and complete speculative requests; merge requests to the same address; return head values. & 128 in flight \\
    OP Destination Table & -- & Retained & Routes operands, head values, and computation results. & -- \\
    Demand-observation interface and event buffering & -- & Added & Provides nonblocking demand observations, SM-side dependence tracking, and buffering for pending events. & 8-entry event queue \\
    L1D (SM) & -- & Added support & Ownership bits control occupancy; source information supports prefetch feedback. & 1 ownership bit per line plus source fields \\
    Ray-intersection units and traversal stack & -- & Disabled & Replaced by learned-rule execution and event-carried progress. & -- \\
    \bottomrule
  \end{tabular}
\end{table*}

\subsection{Reusing State and Request Capacity}
\label{sec:trail-state-mapping}

\begin{figure}[t]
  \centering
  \includegraphics[width=\columnwidth]{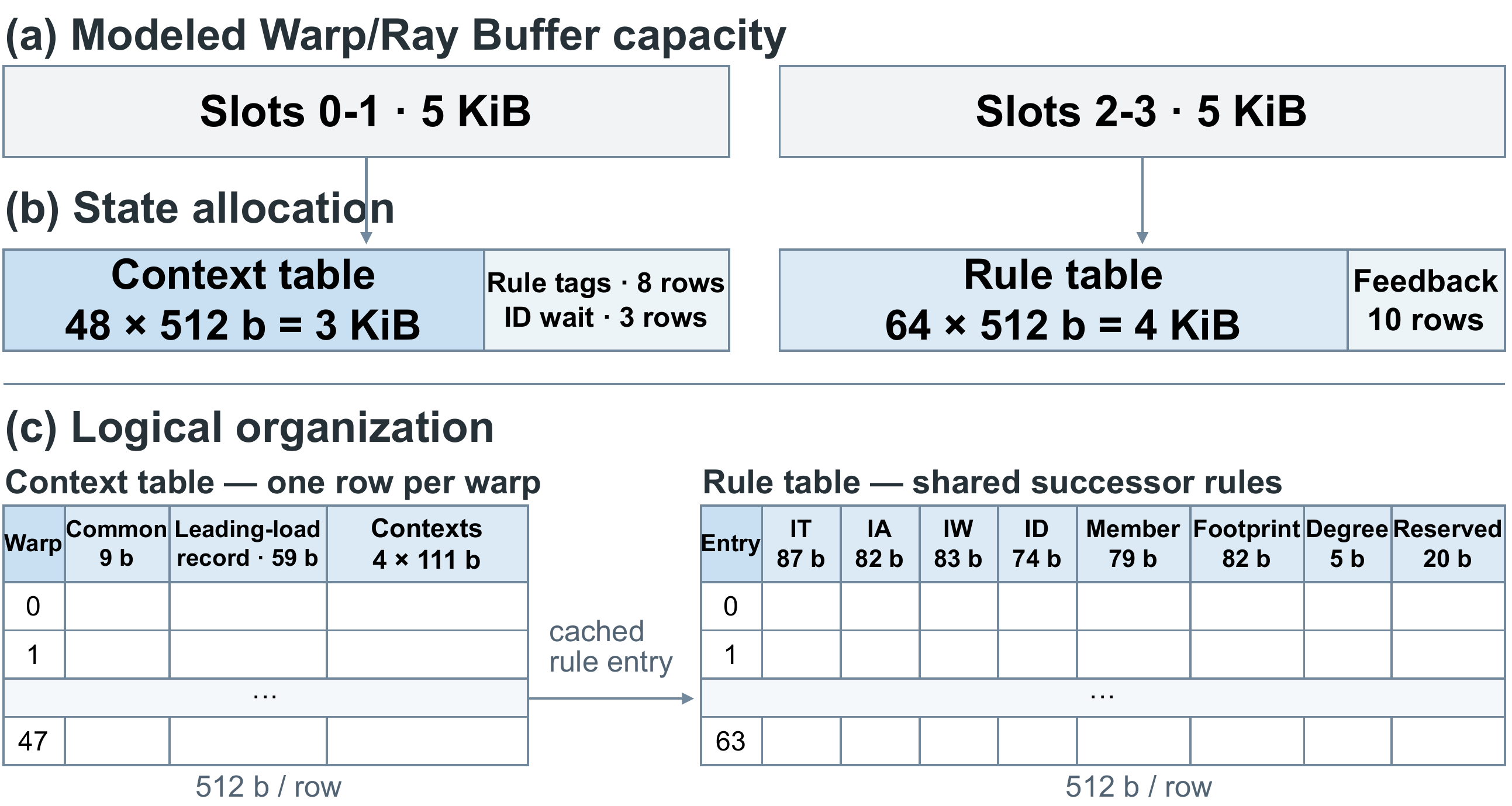}
    \vspace{-2em}
  \caption{Rule and context tables mapped to existing Warp/Ray Buffer storage.}
  \label{fig:trail-state}
\end{figure}

Executing learned work requires both storage for successor rules and capacity to sustain the resulting memory requests. RTA-SMA reuses RTA resources for both purposes. Figure~\ref{fig:trail-state} shows how the rule table and the context table occupy the Warp/Ray Buffer. The modeled RTA organizes this buffer as four 2.5\,KiB slots.

The rule table holds 64 entries of 512 bits. Each entry stores all rules keyed by one leading load, together with its member and footprint descriptors. Rule tags are kept set-associatively with the entries. The context table resides in the Warp/Ray Buffer as native ray state does, with one row per resident warp recording the progression contexts of its demand streams. A context caches the entry of the rule it advances, so most events read that entry directly and check a single tag. A set-associative lookup is needed only when the cached entry is stale. RTA-SMA reuses the SRAM capacity and adds tag matching, with relation computation and updates handled by the logic described below.

An added eight-entry event queue holds demand events and continuations awaiting processing. Admitted requests use the retained memory-access FIFO, miss-status resources, and response FIFO. Requests to the same address merge in the miss-status resources, as concurrent node fetches from different rays do in the native RTA. The event queue bounds work waiting to execute, while the memory resources support requests that have progressed beyond rule execution. In particular, a continuation can generate further work while an earlier request from the same stream remains outstanding. The number of queued events therefore need not equal the number of outstanding requests.

\begin{figure*}[t]
  \centering
  \includegraphics[width=0.8\textwidth]{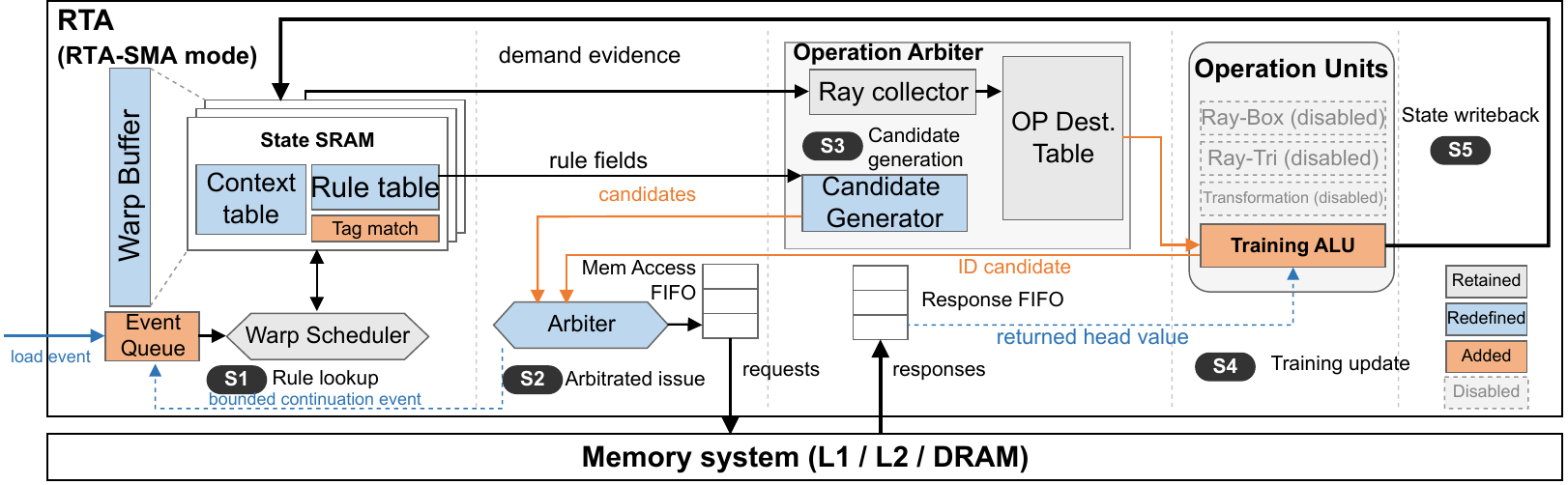}
    \vspace{-1em}
  \caption{RTA-SMA dataflow. IT continuations can re-enter lookup before data returns; indirect candidates use returned head values. S1--S5 correspond to Figure~\ref{fig:rta}.}
  \label{fig:trail-paths}
\end{figure*}

Table~\ref{tab:trail-resource-mapping} summarizes the resource mapping. RTA-SMA retains op\-erand routing through the OP Destination Table, state writeback, and re-entry support. It adds the demand-observation interface and event buffering, state-matching logic, the Training ALU, and L1D ownership and feedback support, and redefines the node-decoder and memory-scheduler functions. Reuse consequently covers both the storage for learned relationships and the resources needed to sustain asynchronous memory execution.

\subsection{Adapting the RTA Dataflow}
\label{sec:trail-dataflow}

The native RTA obtains successor information by fetching and interpreting a node. A trained address-based rule can obtain that information from state already available on the RTA. Waiting for a memory response before applying the rule would delay a stream whose next address is already computable. RTA-SMA therefore places candidate generation before request admission and adds a continuation path that can re-enter rule lookup before data returns. Figure~\ref{fig:trail-paths} shows the resulting paths, with S1--S5 denoting functional positions in the baseline RTA.

Demand execution supplies work through a nonblocking LD/ST interface. After effective-address generation, the LD/ST unit forwards a demand-load event to the event queue while the demand request follows its normal path. If the queue is full, the observation is dropped without delaying the demand. Continuations enter the same queue with a speculative tag that prevents updates to learning state.

At S1, a demand event reads the context of its warp and then the rule entry cached by that context; a continuation uses the predicted successor PC to look up the corresponding rule. The context table and the rule table occupy different banks, allowing state accesses from different events to overlap. Candidate generation at S3 applies the trained address-based rules permitted for that event and expands the next leading address into the requests of the whole stream using the member and footprint descriptors. A new S3-to-S2 connection forwards candidates to the memory scheduler for duplicate filtering, admission, and arbitration. Accepted requests enter the retained memory-access FIFO. An accepted IT candidate may also enqueue a continuation containing the predicted successor PC, address, and depth. Re-entry at S1 then allows the next rule to execute independently of the preceding request's completion.

Demand-derived observations separately reach the Training ALU at S4, and S5 writes the updated learning state. The predecessor entry of an IT sample is given by the leading-load record in the context table, so training updates that entry without a second associative lookup. The ALU supports subtraction, comparison, saturating-counter updates, support counting, and integer multiply-add operations. The OP Destination Table supplies operands from the rule and context tables and the response path. These operations update the rules without requiring completion of the requests generated from them.

The head value of an indirect rule comes from a request that the RTA issues for the head's stream. When its response returns through the response FIFO, the response path invokes S4. S4 combines the value with the learned affine parameters and forwards the tail candidate to S2 for common admission. The response supplies an operand for execution, while learning still requires demand-derived evidence. Training and state writeback can continue when memory pressure defers speculative issue.

\subsection{Keeping Speculation Subordinate to Demand}
\label{sec:trail-admission}

A useful prediction can still hurt performance if its request competes with demand traffic or its fill displaces useful data. RTA-SMA therefore controls speculative work at admission, shared-resource arbitration, and cache allocation. These controls determine how much learned work can use the RTA's execution capacity under current memory-system conditions.

At S2, the arbiter filters duplicate candidates already present in L1D or the miss-status resources, and unissued requests to the same address merge in the miss-status resources. It then applies the configured relation priorities, tracking-resource availability, and outstanding-request budget. Accepted candidates use a common format containing the trigger PC, relation type, footprint, and speculative metadata. The evaluated configuration permits up to two speculative requests per cycle, and the RTA's in-flight tracking resources sustain up to 128 outstanding speculative requests.

Admission also accounts for the footprint of a warp-level load. RTA-SMA applies the triggering load's coalesced footprint to the candidate address and expands it into aligned 32-byte sector requests. The evaluated configuration permits at most 32 sectors per candidate. Loads whose footprints cannot be represented by the compact descriptor do not use footprint expansion. Each expanded request remains subject to duplicate filtering, queue capacity, and the outstanding-request budget.

Demand requests take priority when they contend with speculative requests for an L1D bank or request port. An unissued speculative request remains queued and can retry. When L1D rejects a speculative request, the arbiter suspends new speculative admission for a configured interval and then rechecks resource availability. Retained RTA tracking resources keep speculative requests from consuming demand-side tracking entries. Arbitration and admission controls limit their contention in the shared caches, interconnects, and DRAM.

Speculative cache occupancy is limited to half of the L1D ways in each set. An ownership bit identifies each line counted against this quota. Once the quota is reached, a speculative fill may replace only a speculative-owned line and is dropped if none is available. Demand requests may reclaim speculative capacity, and a demand hit on a prefetched line transfers its ownership to demand execution. Timely hits and late merges provide feedback for adjusting the IA and IW degrees; IW also uses outcomes of prefetches not consumed by demand to control lookahead. Speculative responses fill L1D and may supply values for indirect address generation, but they do not update architectural registers or scoreboards.

This organization connects the learned execution structure to the bandwidth opportunity. Learned rules make requests available before the corresponding demand loads issue. The RTA sustains these requests across independently advancing streams, while admission limits their use of shared resources. Accurate, timely requests can then use otherwise idle bandwidth and shorten the time that demands wait for memory.

\section{Experimental Setup}
\label{sec:experimental-setup}

\noindent\textbf{Simulated System.} We use Accel-Sim~\cite{khairy2020accel} to model the compute and memory configuration of an NVIDIA RTX 5090 at cycle level. To evaluate RTA-SMA, we augment each SM with one RTA modeled after Vulkan-Sim~\cite{saed2022vulkansim} and implement RTA-SMA on this model. We calibrate the simulator configuration against measurements on real hardware. Detailed configuration parameters are listed in Table~\ref{tab:config}.

\begin{table}[t]
\centering
\caption{Baseline GPU and RTA-SMA configuration.}
  \vspace{-1em}
\label{tab:config}
\footnotesize
\setlength{\tabcolsep}{3pt}
\begin{tabular}{@{}p{0.43\linewidth}p{0.53\linewidth}@{}}
\toprule
Parameter & Value \\
\midrule
\multicolumn{2}{@{}l}{\textit{Baseline GPU}} \\
Number of SMs & 170 \\
Core / interconnect / L2 clock & 2.400 / 2.580 / 1.611\,GHz \\
Threads / schedulers per SM & 1536 threads (48 warps); 4 GTO schedulers \\
Registers per SM & 65{,}536 \\
L1 data cache & 128\,KiB; 128\,B line; 32\,B sectors \\
L1D MSHRs & 384 entries; up to 48 merged requests per entry \\
L2 cache & 96\,MiB; 128 sub-partitions; 24-way; 128\,B line \\
DRAM bandwidth & 1.792\,TB/s \\
Additional L2 / DRAM latency & 341 / 423 cycles \\
\midrule
\multicolumn{2}{@{}l}{\textit{RTA}} \\
Number of RTAs & 1 per SM \\
Miss-status entries / request FIFO & 128 entries / 1024 sector requests per SM \\
\midrule
\multicolumn{2}{@{}l}{\textit{RTA-SMA}} \\
Rule capacity / progression contexts per warp & 64 rules per SM / up to 4 contexts \\
IT continuation depth & 4 \\
Maximum IA / IW degree & 7 / 4, adaptive \\
Footprint expansion & Up to 32 sectors per candidate \\
In-flight budget & 128 requests per SM \\
Event queue / issue width & 8 entries per SM / up to 2 requests per cycle \\
Throttle interval / L1D speculative quota & 50 cycles / half of the ways per set \\
\bottomrule
\end{tabular}
\end{table}

\begin{table}[t]
\centering
\caption{Workloads and no-prefetch baseline characteristics.}
  \vspace{-1em}
\label{tab:benchmarks}
\scriptsize
\setlength{\tabcolsep}{2pt}
\begin{tabular}{@{}>{\raggedright\arraybackslash}p{0.40\linewidth}lrr@{}}
\toprule
Benchmark & Abbr. & \shortstack{Memory\\stalls (\%)} & \shortstack{DRAM BW\\util. (\%)} \\
\midrule
Stencil & stencil & 70.33 & 4.31 \\
Dense Matrix Multiply & SGEMM & 67.78 & 2.28 \\
Histogram & histo & 66.44 & 11.57 \\
Particle Filter & PF & 71.47 & $\mathord{<}0.01$ \\
Breadth-First Search & BFS & 55.02 & 3.43 \\
Breadth-First Search & BFS-8M & 67.21 & 19.75 \\
B+ Tree Search & b+tree & 23.81 & 14.48 \\
PathFinder & PT & 43.79 & 41.07 \\
Streamcluster & SC & 77.18 & 82.12 \\
LU Decomposition & LUD & 19.35 & 16.65 \\
BiCG Subkernel & BICG & 94.31 & 3.81 \\
3 Matrix Multiplications & 3mm & 88.90 & 0.71 \\
Gram--Schmidt Decomposition & gs & 94.75 & 0.07 \\
Scalar, Vector and Matrix Multiplication & gesm & 92.11 & 4.38 \\
Symmetric Rank-k Update & SYRK & 87.67 & 0.49 \\
Correlation & corr & 92.27 & 0.02 \\
Covariance & cov & 92.29 & 0.02 \\
3D Laplace Solver & LPS & 71.08 & 3.49 \\
Neural Network & NN & 39.17 & 0.74 \\
Betweenness Centrality & BC & 36.28 & 65.93 \\
\bottomrule
\end{tabular}

\end{table}

\noindent\textbf{Workloads.} We evaluate RTA-SMA using 20 workloads from Rodinia~\cite{che2009rodinia}, Parboil~\cite{stratton2012parboil}, PolyBench~\cite{grauer2012auto}, ISPASS~\cite{bakhoda2009analyzing}, and Pannotia~\cite{che2013pannotia}. Workload selection considers memory stalls and bandwidth utilization under the no-prefetch baseline, as well as diverse memory-access relationships. The selected applications exhibit intra-warp and inter-warp strides, correlations across dynamic loads, and data-dependent accesses. Table~\ref{tab:benchmarks} lists these workloads and their baseline characteristics.

\noindent\textbf{AI workloads.}
We additionally evaluate AI inference operators, including embedding lookups~\cite{naumov2019dlrm}, graph aggregation, KV-cache accesses~\cite{kwon2023vllm}, quantized projections~\cite{lin2024awq,frantar2023gptq}, and MoE dispatch~\cite{muennighoff2025olmoe}, as well as LLM decoding layers~\cite{qwen2024qwen25,dubey2024llama3}.
The operator set covers the access relationships targeted by RTA-SMA and includes normalization and sampling as controls.
We collect decoding traces with vLLM on an RTX 5090 and simulate one intermediate decoding layer following prior work~\cite{hong2024hms,zhang2024llmcompass}.
Table~\ref{tab:ai-configs} lists the models and execution configurations, and Section~\ref{sec:eval-modern} reports the results separately.

\begin{table}[t]
\centering
\caption{Selected LLM decoding-layer configurations.}
  \vspace{-1em}
\label{tab:ai-configs}
\scriptsize
\setlength{\tabcolsep}{2.5pt}
\begin{tabular}{@{}llll@{}}
\toprule
Label & Model & Precision / backend & Context / batch \\
\midrule
Q1.5-B1 & Qwen2.5-1.5B & BF16 & 8K / 1 \\
Q1.5-B32 & Qwen2.5-1.5B & BF16 & 8K / 32 \\
Q7-AWQ & Qwen2.5-7B & AWQ & 2K / 1 \\
Q7-GPTQ & Qwen2.5-7B & GPTQ & 2K / 1 \\
L8-AWQ & Llama-3.1-8B & AWQ & 2K / 1 \\
\bottomrule
\end{tabular}
\end{table}

\noindent\textbf{Metrics.} We report speedup, coverage, accuracy, timeliness, late-prefetch lead time, memory-stall fraction, and DRAM read overhead. All comparisons use the no-prefetch baseline. Coverage is the fraction of demand sectors served by prefetches, including demand hits and merges with in-flight prefetches. Accuracy is the fraction of prefetch sectors admitted to L1D that are used by demand accesses. Timeliness is the fraction of covered demands for which the data reaches L1D before demand. Lead time is measured from prefetch issue to a merging demand. We use geometric means for speedup after aligning instruction counts, and arithmetic means for percentage metrics. Undefined ratios are excluded from the corresponding means. Decode-step GPU execution-time speedup is estimated from the representative layer's simulated speedup and the decoding layers' GPU time share measured on hardware, assuming equal speedups across layers and unchanged work outside them. Main workloads and AI operators run to completion or 1B instructions; decoding-layer experiments execute the complete trace of the selected layer. Sensitivity analysis uses a 100M-instruction window.

\section{Evaluation}
\label{sec:evaluation}

We evaluate the following configurations:
\begin{itemize}
\setlength{\itemsep}{0pt}
\item \textbf{No-prefetch baseline}: the GPU without speculative data prefetching.
\item \textbf{MTA}: a hardware implementation of the classic Many-Thread-Aware GPU prefetcher~\cite{lee2010many}, which leverages the GPU's massive thread-level parallelism to capture stride patterns across warps and covers a broad range of cross-warp strided accesses.
\item \textbf{Snake}: a hardware implementation of an advanced variable-length chain-based GPU prefetcher~\cite{mostofi2023snake}, which follows variable-length stride chains across consecutive load instructions to predict subsequent accesses and generate prefetch requests.
\item \textbf{RTA-SMA ablations}: configurations that examine the roles of successor relationships, progress-state organization, continuations, and concurrent execution. We introduce each configuration in the corresponding analysis.
\item \textbf{RTA-SMA}: the complete RTA-SMA design with all four types of successor relationships enabled.
\end{itemize}

\begin{figure}[t]
\centering
\includegraphics[width=\columnwidth]{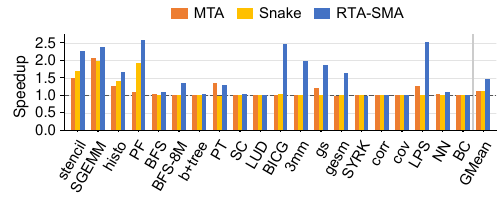}
  \vspace{-3em}
\caption{Normalized performance.}
\label{fig:sota-performance}
\end{figure}

\subsection{Overall Performance}
\label{sec:eval-overall}

Figure~\ref{fig:sota-performance} compares MTA, Snake, and RTA-SMA against the no-prefetch baseline. Across 20 workloads, RTA-SMA achieves a 1.465$\times$ geometric-mean speedup, while MTA and Snake achieve 1.120$\times$ and 1.119$\times$, respectively. RTA-SMA therefore outperforms the two schemes by 30.8\% and 30.9\%, respectively. RTA-SMA outperforms both on 18 workloads and reaches its highest speedup of 2.576$\times$ on \textit{PF}.
On \textit{3mm}, MTA and Snake remain near the baseline, while RTA-SMA achieves a 1.971$\times$ speedup. On \textit{SGEMM}, MTA and Snake already achieve speedups of 2.059$\times$ and 1.997$\times$, respectively, while RTA-SMA further improves performance to 2.375$\times$. Overall, these results show that constructing and executing memory work online enables RTA-SMA to use the RTA to improve performance across diverse GPU applications without materially degrading workloads with limited gains.

\begin{figure}[t]
\centering
\includegraphics[width=\columnwidth]{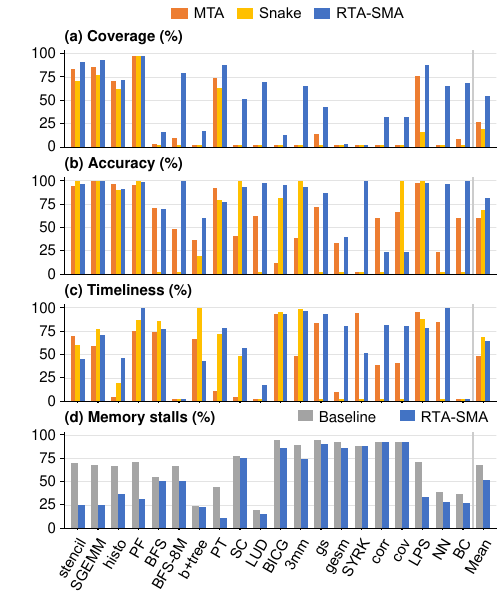}
  \vspace{-3em}
\caption{(a) Prefetch coverage, (b) accuracy, (c) timeliness, and (d) memory-stall fraction.}
\panelref{a}{fig:sota-coverage}
\panelref{b}{fig:sota-accuracy}
\panelref{c}{fig:timeliness}
\panelref{d}{fig:memory-stall}
\end{figure}

\subsection{Exposing Useful Requests Earlier}
\label{sec:eval-effectiveness}

Figures~\ref{fig:sota-coverage} and~\ref{fig:sota-accuracy} report demand-sector coverage and request accuracy, respectively. RTA-SMA achieves the highest coverage on 19 of the 20 workloads, with average coverage of 54.26\% and average accuracy of 81.95\%. Its average coverage is 2.04$\times$ that of MTA and 2.79$\times$ that of Snake. Figure~\ref{fig:timeliness} reports request timeliness; RTA-SMA achieves an average of 64.59\%. These results show that RTA-SMA covers a broad range of demand accesses with high accuracy.

Whether data arrives before demand does not fully capture the progress of a late request. On BFS-8M, only 0.11\% of covered demands have their data arrive before demand, but late requests are issued 129.7 cycles before demand merges on average. Demands can merge with these in-flight requests and wait only for the remaining latency, still enabling a 1.361$\times$ speedup.

Figure~\ref{fig:memory-stall} shows that RTA-SMA reduces the average memory-stall fraction from 67.56\% to 51.95\%. On \textit{PF}, RTA-SMA covers 97.49\% of demand sectors, and the data for 99.82\% of these covered demands arrives before demand. The memory-stall fraction consequently falls from 71.47\% to 31.20\%, yielding a 2.576$\times$ speedup. These results show that advancing memory accesses reduces scheduler-visible stalls when requests arrive early or make sufficient progress before demand.

\begin{figure}[t]
\centering
\includegraphics[width=\columnwidth]{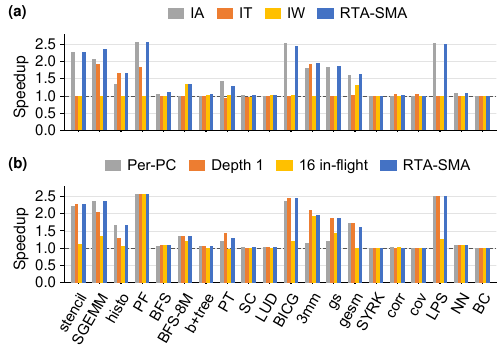}
  \vspace{-3em}
\caption{Performance by (a) enabled relationship and (b) RTA-SMA variant.}
\panelref{a}{fig:eval-relations}
\panelref{a}{fig:performance}
\panelref{b}{fig:eval-organization}
\end{figure}

\subsection{Executing Learned Work on the RTA}
\label{sec:eval-perf}

RTA-SMA benefits from complementary successor relationships
(Figure~\ref{fig:eval-relations}). IA, IT, and IW individually
achieve speedups of 2.553$\times$ on \textit{BICG},
1.664$\times$ on \textit{histo}, and 1.338$\times$ on BFS-8M,
respectively. On \textit{SGEMM}, complete RTA-SMA reaches
2.375$\times$, exceeding the strongest single-relationship
configuration, IA at 2.064$\times$, by 15.1\%.
Stream-based organization allows related load instructions to
share successor rules. Within the measurement window, each of
the two \textit{3mm} kernels has six stream keys, compared with
65 distinct keys under Per-PC organization. Replacing streams
with Per-PC organization reduces speedup from 1.971$\times$ to
1.144$\times$ on \textit{3mm} and from 1.864$\times$ to
1.214$\times$ on \textit{gs}
(Figure~\ref{fig:eval-organization}).

Independent progress allows each relationship to advance when
its inputs become available. IT continuations need not wait for
preceding requests to return data. Limiting continuation depth
to one reduces speedups on \textit{histo} and \textit{SGEMM}
from 1.675$\times$ and 2.375$\times$ to 1.300$\times$ and
2.051$\times$, respectively. Value-dependent ID work instead
advances on matching head responses and accounts for 85.46\%
of prefetched sectors whose first use is timely on
\textit{b+tree}. While ID work waits for data, other ready work
can continue.
Asynchronous request capacity also determines how effectively
RTA-SMA exploits learned rules. Reducing the per-SM speculative
in-flight budget from 128 to 16 lowers speedup from
2.470$\times$ to 1.217$\times$ on \textit{BICG} and from
2.525$\times$ to 1.257$\times$ on LPS. These applications
require sufficient outstanding requests in addition to
predictable successors. The RTA's buffering, tracking, and
response handling provide this execution support.

\begin{figure}[t]
\centering
\includegraphics[width=\columnwidth]{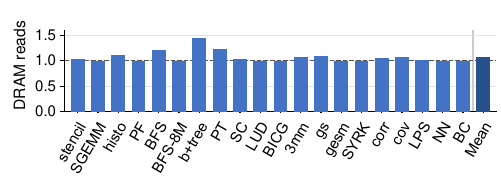}
  \vspace{-3em}
\caption{DRAM reads normalized to the baseline.}
\label{fig:traffic}
\end{figure}

\subsection{DRAM Traffic}
\label{sec:eval-bandwidth}

Figure~\ref{fig:traffic} reports DRAM read overhead relative to the baseline, with read counts aligned by executed instruction count before normalization. On \textit{SGEMM}, DRAM read overhead is only 0.20\%, while speedup reaches 2.375$\times$. On \textit{histo}, 10.59\% DRAM read overhead accompanies a 1.675$\times$ speedup. In contrast, \textit{b+tree} incurs 45.87\% DRAM read overhead but achieves only a 1.054$\times$ speedup. Additional traffic is valuable only when it reduces exposed memory latency.
RTA-SMA bounds speculative requests through demand-first arbitration, duplicate filtering, request budgets, and resource-aware retry. Subsequent demands can hit on data fetched early or merge with outstanding requests, so issuing requests ahead of demand does not necessarily produce an equal amount of additional off-chip reads. Overall, RTA-SMA achieves a 1.465$\times$ geometric-mean speedup with an average DRAM read overhead of 7.06\%. These results show that RTA-SMA achieves substantial performance gains at a modest average off-chip read cost.

\begin{figure}[!t]
\centering
\includegraphics[width=\columnwidth]{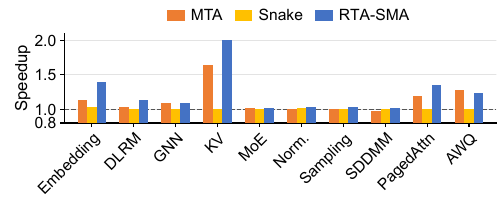}
  \vspace{-3em}
\caption{Speedup of selected AI operators (geometric means within categories). Sampling uses Top-k at batch 16.}
\label{fig:ai-operators}
\end{figure}

\begin{figure}[!t]
\centering
\includegraphics[width=\columnwidth]{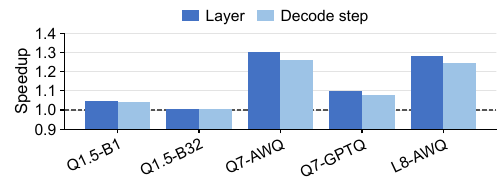}
  \vspace{-3em}
\caption{RTA-SMA layer speedup and estimated decode-step GPU execution-time speedup for selected decoding-layer configurations (Table~\ref{tab:ai-configs}).}
\label{fig:ai-layers}
\end{figure}

\begin{figure*}[t]
  \centering
  \includegraphics[width=\textwidth]{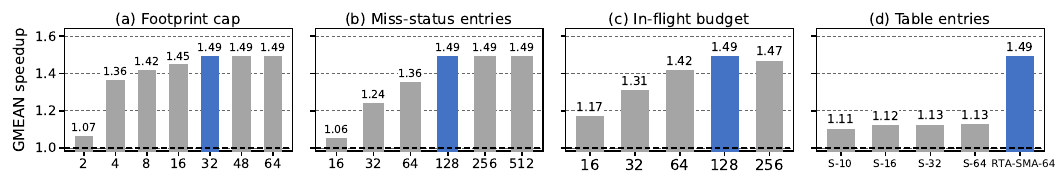}
  \vspace{-3em}
  \caption{Design sensitivity. Blue bars denote default RTA-SMA configuration. In (d), S denotes Snake; suffixes indicate entries.}
  \label{fig:sensitivity}
\end{figure*}

\subsection{Modern AI Workloads}
\label{sec:eval-modern}

RTA-SMA exploits index accesses and intra-block address
relationships in AI operators. EmbeddingBag, KV gather, and
PagedAttention achieve within-category geometric-mean speedups
of 1.387$\times$, 1.999$\times$, and 1.349$\times$, respectively
(Figure~\ref{fig:ai-operators}). In KV gather, relationships
within each block remain useful even when the blocks are
noncontiguous.
Layer-level gains depend on operator time shares and remaining
memory latency (Figure~\ref{fig:ai-layers}). The PagedAttention
and projection benchmarks use Qwen2.5 shapes. Although IA, IW,
or IT can predict over 99\% of global-load accesses in the
evaluated Qwen2.5 decoding layers, predictability alone does
not determine speedup. On Q7-AWQ, PagedAttention achieves
1.700$\times$ but accounts for only 14.1\% of baseline cycles;
projections account for 61.6\% and achieve 1.326$\times$,
yielding a layer speedup of 1.304$\times$. Across the three
quantized configurations at batch size one, layer speedups
range from 1.098$\times$ to 1.304$\times$, corresponding to
estimated decode-step GPU execution-time speedups of
1.081--1.262$\times$.

Larger batches and contexts sustain more concurrent demand
requests, leaving less memory latency for RTA-SMA to hide.
For FP16 PagedAttention, increasing batch size from one to
four at a 2K context reduces speedup from 1.533$\times$ to
1.315$\times$; increasing context length from 2K to 8K at
batch size one reduces it to 1.333$\times$. Consequently,
Q1.5-B32 achieves only 1.005$\times$ despite PagedAttention
accounting for 77\% of decode-step GPU time. MTA and Snake
also remain close to the baseline.

\subsection{Design Sensitivity}
\label{sec:eval-sensitivity}

\noindent\textbf{Footprint expansion.}
As shown in Figure~\ref{fig:sensitivity}, increasing the footprint cap from two to 32 sectors raises the
geometric-mean gain from 6.5\% to 49.4\%. Caps of 48 and 64
provide no further improvement, so RTA-SMA uses 32 sectors.

\noindent\textbf{Asynchronous request capacity.}
Restricting miss-status entries or the in-flight budget to 16
limits the geometric-mean gain to 5.5\% or 17.1\%, respectively.
Increasing either to its default of 128 yields 49.4\%.
Further increasing miss-status entries to 256 or 512 yields
only 49.5\%, while a 256-request budget reduces the gain to
46.8\%, possibly because of additional speculative traffic
and demand contention. RTA-SMA therefore uses 128 miss-status
entries and a 128-request budget.

\noindent\textbf{Rule-table capacity.}
RTA-SMA stores 64 512-bit rule entries (4\,KiB) in two existing
Warp/Ray Buffer slots. Increasing Snake's Tail table from
10 to 64 entries raises its geometric-mean gain from 10.5\%
to 12.7\%, still well below RTA-SMA's 49.4\%. This capacity
increase alone therefore does not close the performance gap.

\subsection{Hardware Cost}
\label{sec:eval-cost}
RTA-SMA places successor rules and progression contexts in the existing Warp/Ray Buffer SRAM and reuses the RTA's re-entrant pipeline and asynchronous memory path. We implement RTA-SMA's incremental hardware listed in Table~\ref{tab:trail-resource-mapping} in synthesizable Verilog, synthesize the logic with Yosys~\cite{wolf2013yosys} and the Nangate45 standard-cell library at 45\,nm~\cite{nangate45}, and model SRAM arrays with CACTI~\cite{balasubramonian2017cacti}. RTA-SMA adds 0.041\,mm$^2$ per SM, 0.8\% of the modeled RTA area (5.2\,mm$^2$, including 32 ray-box and 32 ray-triangle units as configured in Vulkan-Sim~\cite{saed2022vulkansim}). For comparison, a standalone engine with the same functions and capacities, evaluated under the same methodology, must also provide state storage for successor rules and progression contexts, as well as request buffering, in-flight tracking, and response handling, and requires 0.352\,mm$^2$; RTA-SMA incurs about 12\% of this area. Overall, RTA-SMA achieves a 1.465$\times$ geometric-mean speedup with about 0.8\% additional RTA area.

\subsection{Discussion}
\label{sec:eval-discussion}

\noindent\textbf{RTA availability.}
The evaluated workloads do not invoke ray tracing, so RTA-SMA can use the entire RTA. RTA-SMA occupies the Warp/Ray Buffer only when no ray-tracing warps are resident. When native ray-tracing work requires the RTA, it takes priority: RTA-SMA stops accepting events, drains its pipeline, and invalidates its rules and contexts. These states only generate speculative requests and are not part of the program's architectural state, so switching requires no save or restore; on an SM with resident ray-tracing warps, execution reverts to the baseline behavior without RTA-SMA.

\section{Related Work}

\textbf{GPU data prefetching.}
NVIDIA's TMA performs software-initiated asynchronous transfers
between global and shared memory; multidimensional transfers use
tensor maps and explicit tile coordinates~\cite{tma}. RTA-SMA learns
future accesses from ordinary demand loads and issues speculative
cache requests without software annotations, tensor descriptors,
or explicit copy operations.

Prefetchers exploit spatial, temporal, and data-dependent address
relationships~\cite{jouppi1990improving,fu1992stride,nesbit2004ghb,luk1996compiler,ainsworth2016graph,ainsworth2017software,yu2015imp,ainsworth2024triangel},
with GPU designs accounting for SIMT execution, scheduling, and
memory-system constraints~\cite{sethia2013apogee,ganguly2019interplay,jog2013orchestrated,rogers2012ccws,kayiran2013neither,Koo:2017:APC:3079856.3080239}.
MTA exploits thread and warp regularity with adaptive
throttling~\cite{lee2010many}, while CAPS combines CTA-aware
prediction with warp scheduling~\cite{koo2018cta}. Snake combines
intra-warp, inter-warp, and inter-thread correlations with
variable-length chains across load PCs~\cite{mostofi2023snake}.
Spare register-aware prefetching detects dependent load pairs and
injects prefetch instructions whose results occupy unused
registers~\cite{lakshminarayana2014spare}. On CPUs, ICP learns
dependencies among address-generating instructions to prefetch
irregular accesses~\cite{li2026icp}. RTA-SMA organizes learned address
relationships into executable RTA work: successor rules and
progression contexts reside in RTA state storage, while its
asynchronous memory resources sustain speculative requests.

\textbf{Repurposing ray tracing accelerators.}
RTNN maps nearest-neighbor search onto the native ray-tracing
interface~\cite{zhu2022rtnn}, while TTA and HSU extend RTAs for
tree traversal and hierarchical
search~\cite{ha2024generalizing,barnes2024extending}. Heliostat
reuses RTA state, buffers, and memory paths for page-table walks
and proactively initiates predicted
translations~\cite{feng2025heliostat}. These designs derive
traversal progress from an existing target structure. Treelet
prefetching and TTP accelerate native ray tracing by fetching
BVH treelets ahead of traversal or prefetching nodes identified
by traversal-stack entries~\cite{chou2023treelet,tozlu2026ttp}.
RTA-SMA targets accesses without a ready-made traversal structure:
it learns successor rules from demand loads and combines them
with progression contexts to execute speculative memory work.

\textbf{Specialized-hardware reuse.}
Prior work repurposes fixed-function GPU units outside their original domains. LLM.265 uses GPU video engines as tensor codecs for LLM training and inference, while Mi et al. use them for remote KV-cache reuse~\cite{10.1145/3725843.3756078,mi2026efficient}. Both invoke the codec as a distinct offloaded operation. RTA-SMA instead couples the RTA to the demand-load stream and advances speculative memory work online and statefully, subordinate to demand traffic. RTA-SMA thereby extends hardware reuse from offloading a separate operation to hosting an online memory-system service.

\section{Conclusion}

GPU applications can stall on memory while leaving bandwidth
unused because useful requests are exposed too late. This paper
presented RTA-SMA, which uses idle RTAs to perform memory work
ahead of demand. The challenge is to supply executable work
when application accesses provide no predefined traversal
structure. RTA-SMA constructs this structure online: learned
successor rules describe likely future accesses, while independent
progression contexts record how each stream advances. Together,
they enable the RTA's state storage and asynchronous memory
resources to sustain concurrent speculative streams ahead of SM
execution. Across 20 GPU workloads, RTA-SMA achieves a 1.46$\times$
geometric-mean speedup over the no-prefetch baseline with minimal hardware cost. These results
show that constructing executable work from demand behavior
allows idle RTAs to use otherwise unused bandwidth and reduce
application memory stalls.

\bibliographystyle{ACM-Reference-Format}
\bibliography{refs}

\end{document}